\documentclass{article}
\usepackage{graphicx}
\usepackage{amsmath,amsfonts}
\usepackage{algorithmic}
\usepackage{algorithm}
\usepackage{array}
\usepackage[caption=false,font=normalsize,labelfont=sf,textfont=sf]{subfig}
\usepackage{textcomp}
\usepackage{stfloats}
\usepackage{url}
\usepackage{verbatim}
\usepackage{graphicx}
\usepackage{cite}
\usepackage{xcolor}
\usepackage{soul}

\begin{document}

\title{Optical Response of Nanorod Agglomerates for Radiative Thermal Control}

\author{Samaneh Ansari*, Abdul Latif Bamba\footnote{\textit{Samaneh Ansari and Abdul Latif Bamba contributed equally to this work.}}, Ari Essunfeld, 
\\ Alex Kling, Edwin S. Kite, and Hooman Mohseni\footnote{\textit{Corresponding Author}}}
\date{}

\maketitle

\begin{abstract}
Engineered aerosols proposed for warming Mars rely on the optical response of isolated particles, yet particles released into an atmosphere can coagulate, forming agglomerates with altered optical properties. We compare the optical response of an 8~$\mu$m aluminum nanorod (monomer) to that of simulated random agglomerates containing up to 40 monomers using boundary element method (BEM). We evaluate extinction cross-sections and the scattering asymmetry from the visible to the far infrared, averaging agglomerate spectra over random realizations of a Brownian collision model. The nanorod's fundamental extinction resonance and several harmonics appear and persist at nearly unchanged wavelengths across the agglomerate sizes studied, while the dominant peak broadens, the total extinction cross-section grows, and additional resonances emerge at longer wavelengths. A one-dimensional steady-state radiative-convective climate model predicts lower warming per unit aerosol mass as agglomerate size increases, although substantial warming remains possible for the agglomerates considered. The approach can be adopted to other radiative thermal control systems in which particles form agglomerates of uncertain size.
\end{abstract}


\section{Introduction}

Metamaterial design ordinarily assumes that each element can be fixed in position and orientation, so that the collective response follows from a prescribed geometry \cite{Iyer2020}. Particles used for aerosol radiative control \cite{Ansari2024,Dykema2016}, randomized radiative cooling composites \cite{Zhai2017}, and photothermal therapy \cite{Huang2006,Jaque2014} allow no such control. They are dispersed, disordered, often in motion, and lit by broadband light, so the system is described instead by the absorption and scattering cross-sections and asymmetry factor of a turbid medium \cite{Bohren1983}. If the particles respond independently, these follow from orientation-averaged single-particle cross-sections. However, this independence is lost when particles collide and stick together, as they do in a gas \cite{Sorensen2001,Abomailek2025}, a biological fluid \cite{Moore2015}, or a blended polymer composite \cite{Hore2010,Hore2012}. In these cases, the material responds as an agglomerate rather than as an engineered single particle. In this study, we assess how aggregation of metallic nanorods designed for planetary radiative control \cite{Richardson2026} changes their optical response and the warming they produce per unit aerosol mass.

Mars warming is the case that motivates this work \cite{DeBenedictis2025,Marinova2005,Wordsworth2019,Kite2026}. Present-day Mars is cold, and its thin CO$_2$ atmosphere provides only about 5~K of greenhouse warming through absorption in the 15~$\mu$m band, while the surface radiates to space through spectral windows near 10 and 22~$\mu$m. Warming by more than 35~K would be needed for seasonal meltwater \cite{Ansari2024,Richardson2026}. In previous work \cite{Ansari2024} we proposed warming Mars with engineered aerosols made from materials abundant at its surface, randomly oriented aluminum nanorods less than 10~$\mu$m long with a rectangular cross-section, and estimated warming per unit mass more than 5000 times greater than that of proposed artificial greenhouse gases. Our subsequent study \cite{Richardson2026} tracked the release and atmospheric transport of such nanorods in a Mars global climate model. Together with other work \cite{Alyones2025}, these studies indicate that warming is most efficient for particles that block thermal infrared, attenuate incoming sunlight weakly, and remain airborne for a long time. For the nanorods, near-isotropic scattering of thermal infrared and forward scattering of sunlight are main contributors \cite{Ansari2024,Richardson2026}.

\begin{figure*}[!h]
\centering
\includegraphics[width=\textwidth]{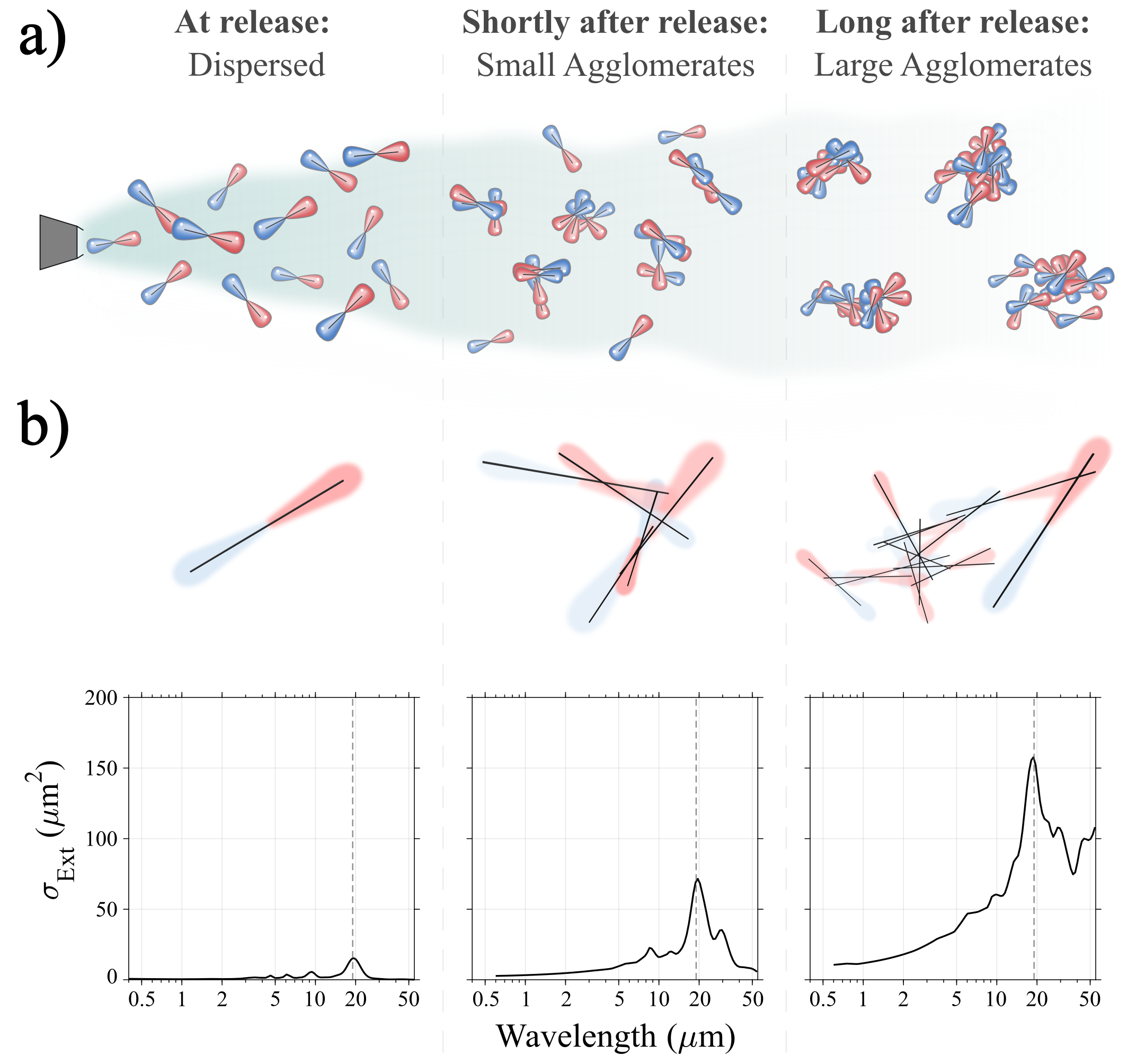}
\caption{ Evolution of an engineered nanorod cloud in the Martian atmosphere. (a) Schematic progression from dispersed monomers at release to small and then larger agglomerates as particles agglomerate. (b) Representative particle geometries and corresponding extinction spectra, illustrating the persistence of the principal resonance as the cross-section increases and the spectrum broadens with agglomerate growth. Dashed lines mark the principal resonance wavelength of the isolated nanorod. The stages are illustrative and do not specify agglomeration timescales.}
\label{fig_concepts}
\end{figure*}

Both previous climate studies described the aerosol with isolated-particle optical properties. Agglomeration is nevertheless likely for an engineered aerosol released on Mars, especially near the release point where the number density is highest \cite{Seinfeld2016}. Agglomeration is known to affect natural Mars dust as well \cite{Bertrand2022}. Whether the nanorods retain the optical properties they were designed for once they have clumped is therefore an open question (Fig.~\ref{fig_concepts}).

Part of the relevant physics is known from other systems. Plasmon hybridization in capacitively coupled particles and charge-transfer modes in electrically connected particles are well studied \cite{Nordlander2004,Prodan2003,Halas2011,Sherman2024,Fedorov2022,Koya2017,Wen2015}. Random aggregation of gold nanorods red-shifts and broadens the longitudinal plasmon resonance \cite{Pratap2022,Pratap2023,Chen2017}, whereas side-by-side assembly in polymer films tends to blue-shift \cite{Hore2010,Hore2012}. Fractal soot agglomerates have been treated with the superposition T-matrix method \cite{Liu2008}, and randomly oriented silver nanowire films have been characterized in the infrared \cite{Larciprete2012}. These studies concern nanorods far shorter than a thermal infrared wavelength, planar films, or spherical primary particles. The extinction cross-sections and asymmetry factor of three-dimensional random agglomerates of micrometer-long metallic nanorods, across the visible to far-infrared range and in the form a climate model requires, have received far less attention. Supplying that description is the aim of this work.

The problem is not unique to Mars. Wherever the deployed state is an agglomerate of uncertain size, the ensemble's response may differ from the individual particle's design. Nanoparticles in serum and cell culture media aggregate through protein adsorption and ionic screening \cite{Moore2015}, and for gold nanorods in photothermal therapy such clusters lower the laser power needed for ablation \cite{Chen2017} and broaden the near-infrared response of tissue phantoms \cite{Pratap2023}. In polymer composites for radiative cooling, random fillers are the norm and their dispersion state governs the optical response \cite{Zhai2017,Hore2012}. The approach developed here carries over to these settings with a change of particle and host medium.

We consider an aluminum nanorod 8 $\mu$m long with a 60 nm square cross-section, referred to hereafter as the monomer (left side of Fig.~\ref{fig_concepts}).  We assess the isolated particle, and random agglomerates of up to 40 nanorods. We generate random agglomerates, compute the relevant optical properties with a boundary element method from the visible to the far infrared, and average over random realizations. These low-fractal dimension agglomerates have high drag, and therefore their gravitational settling speed is not much greater than that of single nanorods. We feed these results into a one-dimensional steady-state radiative-convective climate model to estimate surface warming as a function of agglomerate size. Section~II describes the monomer and the agglomerate model. Section~III presents the optical and climate simulation results, and Section~IV concludes.

\section{Single particles and agglomerate formation}

We assume particles are released into Mars' atmosphere as dispersed monomers, and then agglomerate. 
To study the post-agglomeration optical properties, we generate simulated agglomerates each having $n=2$ - 40 monomers We use a first-passage Brownian collision scheme based on Ref. \cite{Abomailek2025}, a modification of the Smoluchowski-radius method for 1D nanoparticles described in \cite{Boies2019}.
Our code is open-sourced \cite{Essunfeld2026}.

Each agglomerate is built by starting with a single monomer and adding monomers one at a time:
\begin{itemize}
    \item \textit{Step (1):} Release a new monomer with random position and orientation from a point on a sphere that encloses the current agglomerate. 
The monomer follows a Brownian trajectory. 
Each step, the monomer reorients randomly and then moves in a random direction by a distance equal to the minimum surface-to-surface distance between itself and the existing agglomerate.
\item \textit{Step (2):} If the monomer contacts the agglomerate, it is fixed in place; the algorithm then returns to Step (1). If the monomer leaves the enclosing sphere without contacting the agglomerate, it is either removed or returned to the sphere with the appropriate first-passage probability. 

\end{itemize}

Our modeled agglomerates grow by particle-cluster aggregation, in which monomers are added one at a time to a single seed. Thus, we ignore cluster-cluster collisions \cite{Abomailek2025}.
Fractal dimension ($D_f$) is obtained using a box-counting method on the projection of each agglomerate. Across five seeds per agglomerate size, $D_f$ increases from 1.24 at $n=2$ to 1.4 at $n=40$ and continues to increase for $n>40$ before plateauing, consistent with Fig.~7B in Ref. \cite{Abomailek2025}. 

\section{Results}
\subsection{Optical simulation results}
The optical simulations for single particles (monomer) and agglomerates in this work used an open-source boundary element method (BEM)\cite{Betcke2021BemppCL}. We have verified the BEM simulations by showing agreement between the simulation results of a metallic dipole and the theoretical expectation based on Mie theory. Additionally, we simulated particles from previous studies\cite{Richardson2026,Ansari2024} using BEM and verified that the simulation outputs match the previous FDTD results. 

The simulation output consists of the scattering cross-section, absorption cross-section, and scattering asymmetry parameter over wavelengths from 0.6 $\mu$m to 55 $\mu$m. Three mesh structures were utilized for three wavelength regimes: the visible and short-wave infrared, mid-wave infrared, and far infrared. Because the wavelength sampling varied slightly between simulations, all spectra were interpolated onto a common logarithmically spaced grid of 120 points prior to averaging. The material data for Aluminum was taken from \cite{Raki1995}.

\begin{figure*}[!h]
\centering
\includegraphics[width=\textwidth]{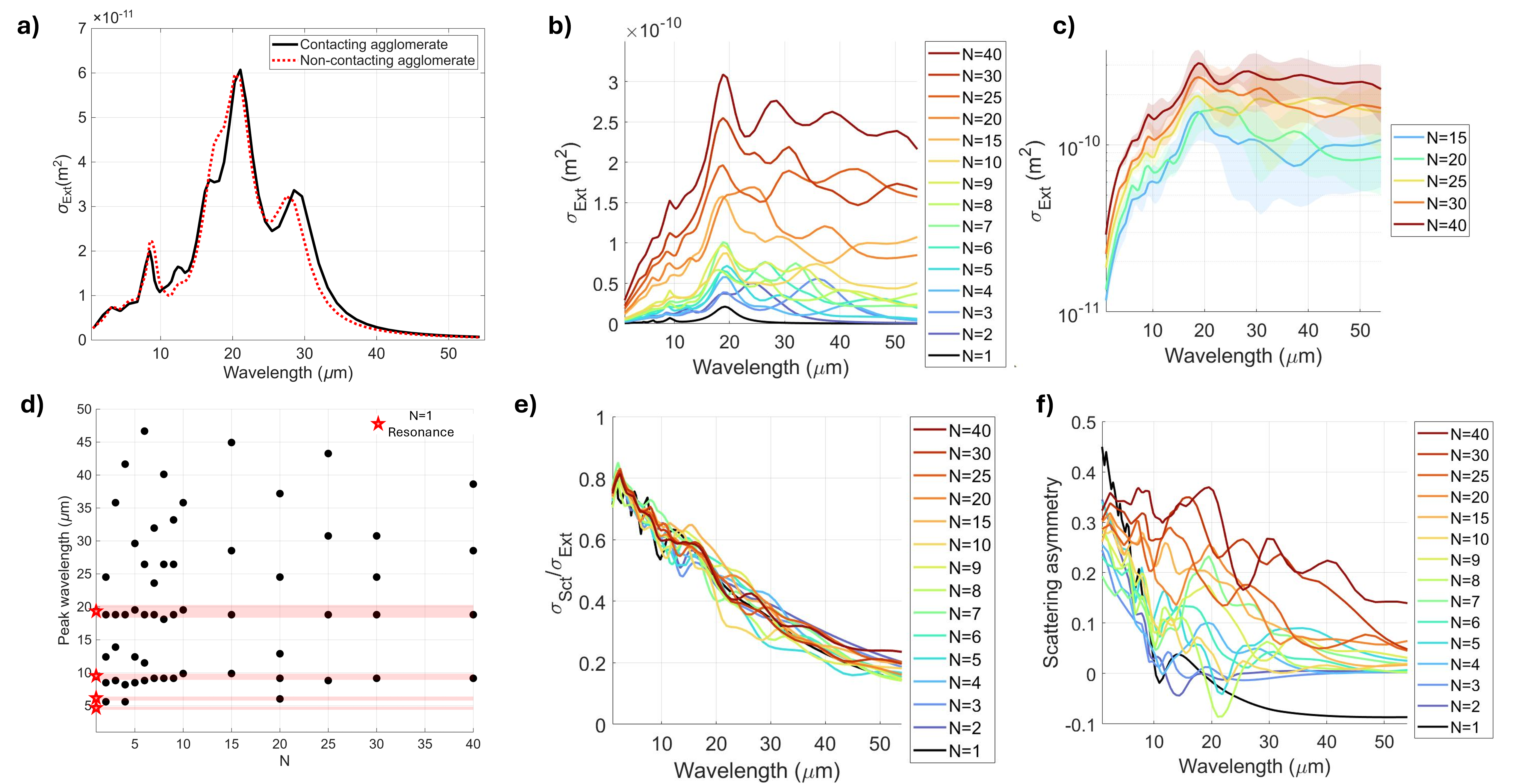}\caption{Optical simulation results. a) Comparison of an agglomerate with contacting monomers with one in which the minimum distance of monomers is ~3 nm. The overall geometry is the same. b) Extinction cross-section $\sigma_{\mathrm{ext}}$ versus wavelength for a single aluminum nanorod (black) and for random agglomerates of increasing nanorod number (colored curves). c) Variability of the optical response per realization for large agglomerates. The solid lines are the average extinction cross-section, and the shaded area depicts the standard deviation. d) Extracted peak wavelengths of the average extinction cross-sections for each N. Stars depict the resonance wavelength for a single particle and circles show the resonance wavelengths for agglomerates. The red shaded region marks the peak wavelengths of the extinction cross-section of the single aluminum nanorod. e) The ratio of scattering cross-section to extinction cross-section for the single particle (black) and agglomerates (colored curves). f) The scattering asymmetry parameter for single aluminum nanorod (black) and agglomerates (colored curves).}
\label{fig2}
\end{figure*}

In the present work, monomers within an agglomerate are modeled as colliding and sharing a contact area. This approach differs from many studies of deeply sub-wavelength plasmonic nanoparticles \cite{ Nordlander2004,Prodan2003,Halas2011,Sherman2024, Fedorov2022,Koya2017,Wen2015} where the transition from a non-touching to a touching configuration can fundamentally alter the optical response through the emergence of charge-transfer plasmons and changes in plasmon hybridization. To investigate whether the contact between the monomers substantially changes the optical response, we have simulated a realization of a cluster with touching particles and with a minimum distance of 3 nm between the particles. We chose an agglomerate with four particles as smaller agglomerates are more sensitive to changes in geometry. The resulting extinction cross-section is shown in Fig \ref{fig2}(a). We find that, for the agglomerates considered here, the overall optical response is relatively insensitive to particle contact, with variation in peak location and magnitude within 5 percent of each other. 

To capture variability arising from the stochastic nature of agglomerate formation, multiple independent realizations were simulated for each agglomerate size. We then present the optical response as the average of the individual realizations' responses. For agglomerates with fewer than five monomers, we generated ten realizations, while we generated five realizations for larger agglomerates.

The evolution of the ensemble-averaged extinction cross section with agglomerate growth is shown in Fig. \ref{fig2}(b), where N denotes the number of monomers within an agglomerate. The single particle's average optical response is shown as a black curve for comparison. The average optical response of a single particle was simulated using BEM per methods described in \cite{Ansari2024}. As agglomeration proceeds, the dominant extinction resonance broadens and increases in magnitude, while additional resonances emerge at longer wavelengths. 

The variations in the extinction cross-section across the five simulated realizations for selected large agglomerates are displayed in fig.\ref{fig2}(c). The shaded area corresponds to one standard deviation from the average response. We observe that the variations are wavelength-dependent. Although differences between realizations exist, the ensemble-averaged response captures the dominant spectral features relevant to the climate simulations. 

The peak positions extracted from the ensemble-averaged extinction spectra for each N are highlighted in fig. \ref{fig2}(d). Interestingly, all agglomerates retain the fundamental extinction resonance and several of its harmonics despite being complex structures with multiple random current paths.  

The ratio of the scattering cross-section to the extinction cross-section is shown in Fig. \ref{fig2}(e). The decreasing ratio at longer wavelengths indicates that absorption contributes a progressively larger share of the extinction relative to scattering.

 Finally, Fig. \ref{fig2}(f) presents the scattering asymmetry parameter for the agglomerates. We observe a trend of agglomerates becoming more forward scattering in longer wavelengths as more monomers are included.

 For a warming aerosol, the desired optical response is strong extinction per unit mass within the thermal infrared windows while maintaining relatively low extinction at short wavelengths. However, continued agglomerate growth also modifies the scattering asymmetry and optical response at shorter wavelengths, resulting in diminishing improvements as the agglomerate becomes larger. While the optical response provides insight on warming efficiency of a particle based on its resonance wavelength and peaks, optical properties alone are insufficient to predict climate performance. Nonetheless, these optical figures of merit provide insight into the spectral response of the particles and agglomerates, and are used as inputs to climate simulations, discussed next.

\subsection{Climate simulation results}
\begin{figure*}[!h]
\centering
\includegraphics[width=\textwidth]{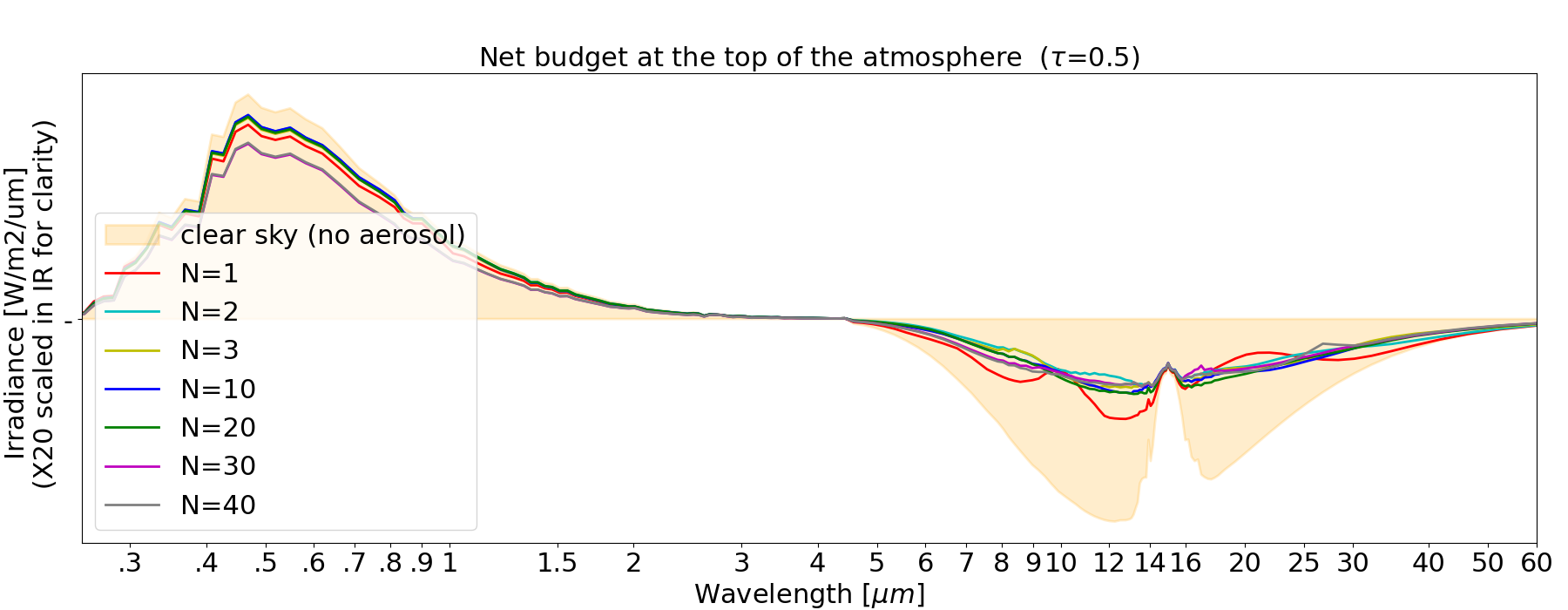}
\caption{Net radiative fluxes (downwards-upwards) at the top of the atmosphere as a function of wavelength. Aerosol cases show the instantaneous aerosol forcing on the radiative budget for an optical depth ($\tau$) of 0.5.}
\label{fig_climate}
\end{figure*}

The average scattering asymmetry, scattering cross section and absorption cross-section are input to a one-dimensional, steady-state radiative-convective climate model with 24 vertical layers to assess the effects of the agglomerates on martian surface temperatures. The cross-sections are normalized as efficiencies, e.g. $Q_{ext}=\sigma_{ext} / \pi R_{eq}^2$, with $R_{eq}^2$ the radius for a sphere of equivalent volume to the agglomerate. The radiation code, which includes gaseous absorption by atmospheric carbon dioxide, is based on \cite{Toon1989}, with a recent implementation in \cite{Haberle2019}, and available at \url{https://github.com/mars-terraforming-research/TerraScreen}. The solar-zenith angle is set to $60^\circ$, which is the daytime average value for a rapidly-rotating planet. The model is run to radiative equilibrium, which is attained when net radiative fluxes (downwards - upwards) are close to zero (in practice, we use $<$1~W/m$^2$) when integrated over all wavelengths at the top and at the bottom of the atmosphere, including a convective adjustment to the lapse rates in order to produce physically-consistent temperature profiles. Fig. \ref{fig_climate} shows the top of atmosphere net budget (downwards - upwards) as a function of wavelength for a clear-sky reference atmosphere free of aerosols. Although the CO$_2$ absorption window at $\sim$15~$\mu m$ is evident, most of the thermal radiation radiates to space, so greenhouse agents would be needed to retain heat. The instantaneous radiative forcing, which is obtained by calculating the radiation fluxes while holding the temperatures constant, shows strong warming potential for the single nanorod case (N~=~1 on Fig. \ref{fig_climate}), with low extinction at 0.24-4.5~$\mu m$ that preserves most of the absorbed solar radiation, and high extinction at 4.5 - 60 $\mu m$ that minimizes radiative losses in the thermal infrared. 

All agglomerates (size N=2-40 in Figure \ref{fig_climate}) show further reduction in the thermal radiative losses, which favors warming.  Small agglomerates (size N=2-20) absorb more solar radiation, which is also beneficial. The largest agglomerates (N~=~30-40) reflect more sunlight ('albedo' effect), which is undesirable. To understand the net effect of the agglomerates on the climate, we run the climate model to radiative equilibrium, which converts the divergence of the radiation fluxes in each atmospheric layer into local heating, changing the temperature profile until the atmosphere is in equilibrium.  

\begin{figure}[!h]
\centering
\includegraphics[width=\columnwidth]{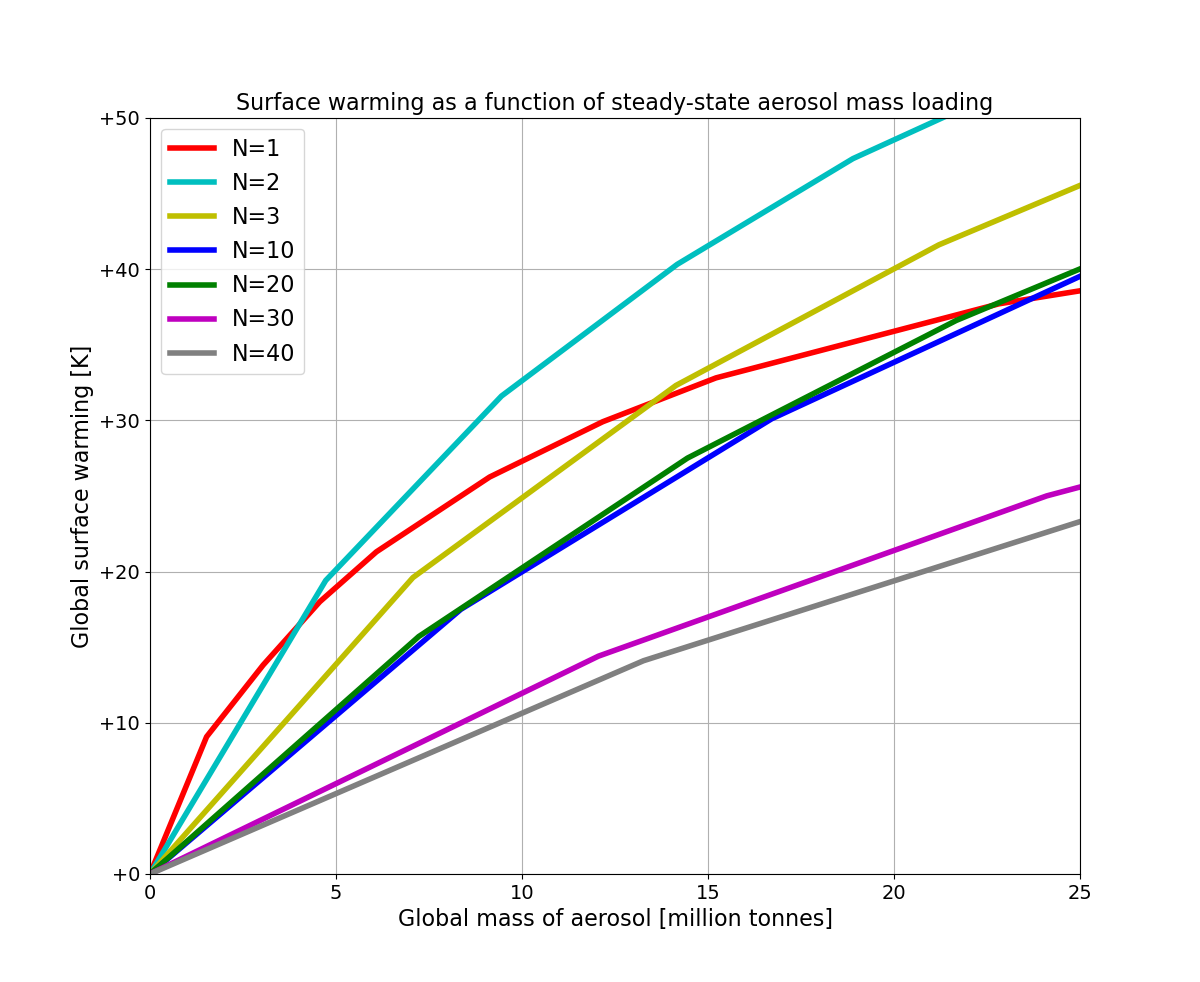}
\caption{Predicted global warming of Mars as a function of the mass of agglomerates injected in the atmosphere.}
\label{fig_temperature}
\end{figure}

Equilibrated results are presented in Fig. \ref{fig_temperature}, which shows the global warming potential as a function of the total mass of agglomerates present in the atmosphere. The total mass is estimated by multiplying the agglomerate column amounts in $\mathrm{[kg/m^2]}$ simulated by the one-dimensional climate model by the total surface area of Mars ($S_M\sim 1.45 \times 10^8 \;\mathrm{[km^2]}$). 

Fig. \ref{fig_temperature} shows that a few million of tonnes globally of the single nanorod aerosol (N~=~1) gives several tens of degrees in global warming. Results are similar for small size agglomerates (N~=~2-20), which suggest that aerosol warming from nanorods are robust to agglomeration. Agglomerates of larger sizes (N~=~30-40) show a decrease in mass-efficiency (less warming per kg), due to the decrease in absorbed solar radiation (higher albedo). 

\section{Conclusion}
Random agglomeration of aluminum nanorods preserves the peak resonance of the isolated particle, while modifying the magnitude, bandwidth, and angular distribution of the optical response. For agglomerates containing up to 40 nanorods, the fundamental extinction resonance and several higher-order harmonics remain near their single-rod wavelengths, while the dominant peak broadens, the total extinction cross-section increases, and additional resonances emerge at longer wavelengths (Fig.~\ref{fig2}). These longer-wavelength features are consistent with effective optical lengths extending beyond an individual nanorod. Climate calculations predict less warming at a fixed aerosol mass as agglomerate size increases. However, aggregation poses a manageable penalty from a radiative forcing perspective, because broadband absorption in the thermal infrared persists even though other aspects of the single-particle response do not. 

Future work should extend the particle-cluster growth model for monomers of different shapes and material compositions, such as disks, crumpled sheets, magnesium aggregates, and 2D materials. We would also investigate cluster-cluster collisions, which we excluded here and that could produce different geometries, optical responses, and settling behavior. Larger agglomerates, distributions of nanorod dimensions, and attachment to natural Martian dust should also be examined to assess how well the present results represent an evolving atmospheric aerosol.

\section*{Acknowledgments}
This research was supported in part through the computational resources and staff contributions provided for the Quest high-performance computing facility at Northwestern University, which is jointly supported by the Office of the Provost, the Office for Research, and Northwestern University Information Technology. A.L.B. gratefully acknowledges support from the National Science Foundation Graduate Research Fellowship Program and the Northwestern University Ryan Fellowship. This research used resources provided by the University of Chicago’s Research Computing Center.
This work was funded in part by Astera Institute.

\section{Affiliations}
Samaneh Ansari, Abdul Latif Bamba, and Hooman Mohseni are with the Electrical Engineering Department, Northwestern University, Evanston, IL 60208 USA (e-mail: hmohseni@northwestern.edu).
Ari Essunfeld was with Astera Institute, 1351 Ocean Ave., Emeryville, CA 94608. He is now with Department of Mechanical and Aerospace Engineering, Princeton University, Princeton, NJ 08544.
Edwin Kite is with Department of Geophysical Sciences, University of Chicago, Chicago, IL 60637 and Astera Institute, 1351 Ocean Ave., Emeryville, CA 94608. Alex Kling is with Astera Institute, 1351 Ocean Ave., Emeryville, CA 94608.

\bibliographystyle{IEEEtran} 
\bibliography{ref}

\end{document}